\documentclass[sigconf,nonacm]{acmart}

\usepackage{multirow}
\usepackage{tikz}

\begin{document}

\title{DynaMAP: Multi-Mapping Routing with Adaptive Merging and Branch Prediction for Dynamic Quantum Circuits}

\author{Mingfei Zhang}
\affiliation{%
  \institution{Shanghai Jiao Tong University}
  \city{Shanghai}
  \country{China}
}
\email{zloveq1314@sjtu.edu.cn}

\author{Anbang Wu}
\authornote{Corresponding authors.}
\affiliation{%
  \institution{Shanghai Jiao Tong University}
  \city{Shanghai}
  \country{China}
}
\email{anbang@cs.sjtu.edu.cn}

\author{Pu Pang}
\authornotemark[1]
\affiliation{%
  \institution{Shanghai Jiao Tong University}
  \city{Shanghai}
  \country{China}
}
\email{pangpu@cs.sjtu.edu.cn}

\begin{abstract}

Dynamic quantum circuits (DQCs) rely on mid-circuit measurements and classical control flow to adapt execution at runtime, causing different branches to produce divergent qubit mappings. Existing compilers enforce a single mapping at branch joins and loop boundaries to keep compilation tractable, incurring substantial SWAP overhead for mapping reconciliation. We present DynaMAP, a multi-mapping routing framework that reduces execution overhead at an acceptable compilation cost by preserving multiple qubit mappings across control-flow boundaries. DynaMAP integrates three techniques: adaptive soft and hard merging to bound mapping growth under a configurable budget, multi-entry loop optimization to reduce per-iteration restoration cost for loops with unknown iteration counts, and prediction-guided routing that combines path-specific lookahead with cross-shot branch prediction to minimize expected SWAP and repair overhead without runtime recompilation. Across different dynamic benchmarks, DynaMAP reduces expected SWAP counts by up to 44.71\% on average (peaking at 91.65\%) over LightSABRE and up to 50.20\% on average (peaking at 87.08\%) over DynamiQ.

\end{abstract}


\maketitle
\pagestyle{plain}
\setlength{\emergencystretch}{3em}

\section{Introduction}
\label{sec:intro}
With the continuous advancement of quantum computing hardware, the increasing maturity of mid-circuit measurement (MCM)~\cite{baumer2024efficient,wang2026realization} and real-time classical feedback technologies~\cite{corcoles2021exploiting,lee2026rapid}, dynamic quantum circuits (DQCs) are emerging as an important execution paradigm in quantum computing~\cite{chen2026framework,shirgure2026scalable}. Dynamic circuits allow quantum programs to determine subsequent operations based on runtime measurement outcomes, providing critical support for adaptive quantum algorithms, quantum error correction, and fault-tolerant quantum computing~\cite{corcoles2021exploiting, ryananderson2021realization, perlin2026fault,venere2026realtime}. However, the introduction of dynamic control flow also poses new challenges to conventional quantum compilation techniques. Because conditional branches, loops, and nested control structures are determined at runtime based on measurement outcomes, the actual executed sequence of quantum gates and their interactions cannot be fully determined at compile time~\cite{zou2024lightsabre,chen2026framework,benbetka2027mapping,schulte2026shuttling}.

This challenge is particularly pronounced in qubit routing, where dynamic control flow exposes routing decisions to the uncertainty of future structural branching and causes different branches to yield divergent exit mappings for control structures~\cite{zou2024lightsabre,chen2026framework,benbetka2027mapping,schulte2026shuttling}. If all subcircuits are compiled separately as in static circuits, the number of subcircuits the system must compile grows exponentially as the number of control nodes increases, making it difficult to directly compile complex, large-scale circuits~\cite{chen2026framework,schulte2026shuttling}.

\begin{figure}[t!]
    \centering
    \includegraphics[width = \columnwidth]{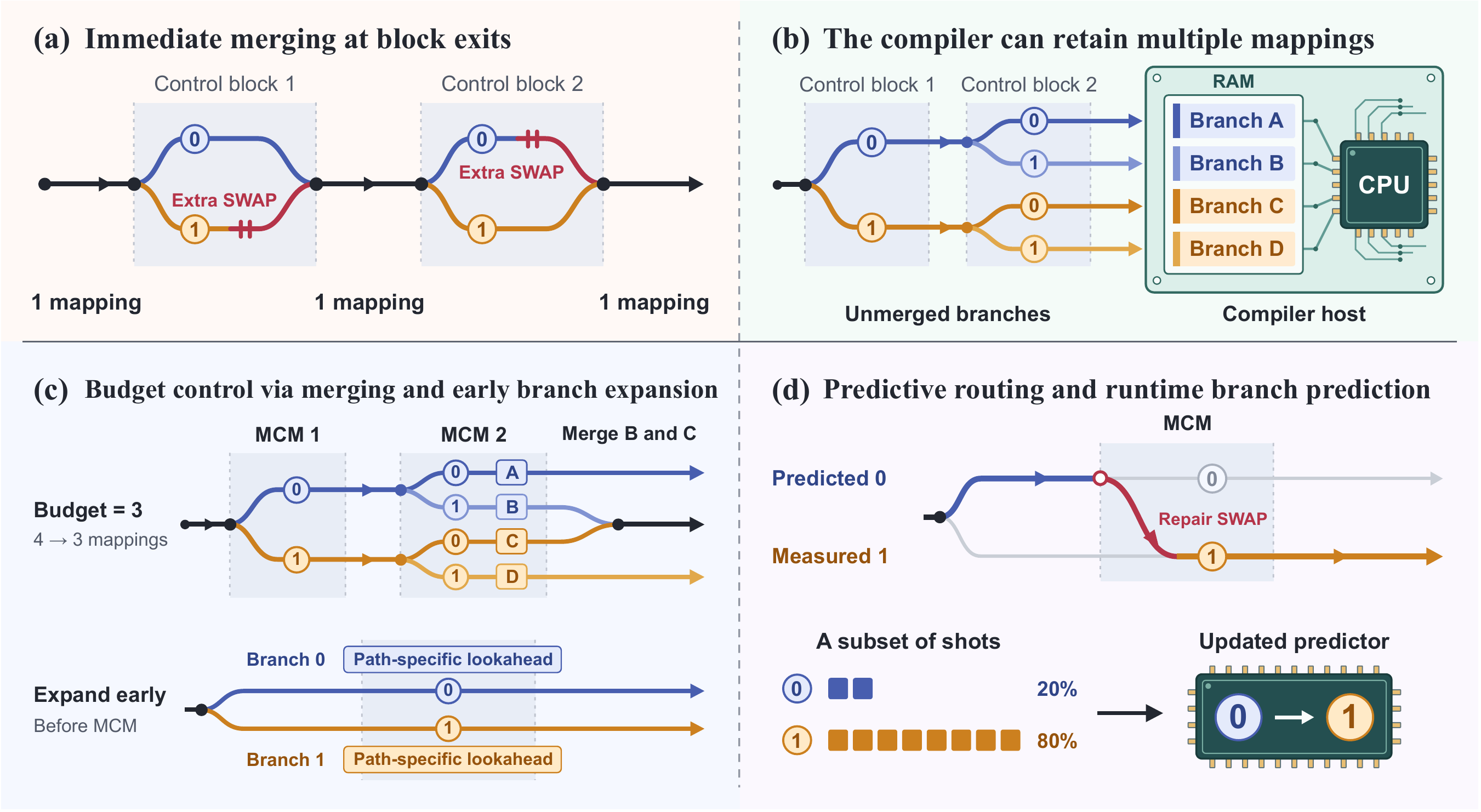}
    \caption{(a) immediate merging at block exits adds reconciliation SWAPs; (b) retaining multiple mappings avoids repeated merging; (c) budget-controlled merging and early branch expansion balance compilation cost with path-specific lookahead; and (d) predictive routing uses cross-shot measurement history for runtime branch prediction.}
   \label{fig:insight}
\end{figure}

Existing compilation methods guarantee compilation feasibility by merging the mappings of different branches at the exits of control structures~\cite{zou2024lightsabre,benbetka2027mapping,schulte2026shuttling}, as shown in Figure \ref{fig:insight}(a). For example, they restore branch exit mappings to the entry mapping to ensure connectivity between the circuits before and after the control structure, or merge multiple branches into the mapping of one of the branches to optimize merging overhead and subsequent circuit routing. This approach effectively suppresses branch growth, enabling the system to primarily maintain a single compilation path, with branches expanding only temporarily within the control flow.

In fact, the full-expansion process and existing methods correspond to two special cases. Independently optimizing each subcircuit without introducing additional merging overhead benefits dynamic circuit execution, but may make large-scale circuits infeasible to compile. Conversely, merging branches at every control node ensures compilation feasibility, but as the number of control nodes increases, the growing number of merges drives up execution overhead. Allowing the system's primary compilation path to expand into multiple paths, as shown in Figure~\ref{fig:insight}(b), has the potential to achieve low-overhead execution under controlled resources.

Based on this observation, our \textbf{key insight} is to consider the trade-off between execution and compilation overhead: by pruning similar or over-limit compilation branches in real time during execution, we control resource consumption during the compilation process while reducing circuit execution overhead. Based on this insight, we propose \textbf{DynaMAP} and three core methods to address the major challenges:

\textbf{Branch pruning tackles the challenge}: How can we utilize compilation resources while curbing the continuous explosion in the number of branches to enable effective circuit compilation? We relax the branch merging condition so that each branch obtains its own optimized routing path and proceeds to subsequent primary-path routing with its respective mapping, as shown in Figure \ref{fig:insight}(c). At the same logical point, different branches differ only in their mappings: if the mappings are similar, we perform a simple merge, termed "soft merging"; if the mappings of different branches differ significantly and the number of branches exceeds the preset upper limit upon exiting a control node, we perform "hard merging," controlling the total number of branches by grouping and merging similar mappings.

\textbf{Loop optimization tackles the challenge}:  How can we effectively compile loop structures with statically unknown iteration counts under multiple branches? When multiple branches enter a loop, we perform temporary transformation and optimization on the branches based on information such as the loop circuit structure and qubit interaction graph to obtain an optimized mapping set. Each mapping in the set only needs to return to the set after traversing the loop body; upon completion, execution exits the loop body with this optimized mapping set.

\textbf{Branch prediction tackles the challenge}: How can we determine which branch the circuit will take during dynamic execution when further optimizing the forward circuit routing of different branches within control structures? To enable routing optimization of the forward circuit based on different branches, we unfold the branches through advance prediction to obtain different routing paths for the forward circuit, as shown in Figure \ref{fig:insight}(c). To determine which specific path to take during actual execution, as shown in Figure \ref{fig:insight}(d), we consider the characteristic that circuits are executed over multiple shots: a small fraction of shots randomly guesses the measurement outcomes, transforming the mapping before the entry of the control structure upon a misprediction, while subsequent shots optimize the prediction based on the recorded measurement outcomes to reduce transformation overhead.

Experimental results demonstrate the effectiveness of DynaMAP in reducing routing overhead. DynaMAP reduces expected SWAP counts by up to 44.71\% on average (peaking at 91.65\%) compared to LightSABRE, and by up to 50.20\% on average (peaking at 87.08\%) compared to DynamiQ.

We summarize key contributions of the work as follows:

\begin{itemize}
    \item We propose \textbf{DynaMAP}, a multi-branch routing framework for dynamic quantum circuits that balances compilation and execution overhead by preserving multiple qubit mappings across control-flow boundaries. 
    \item We develop a \textbf{Branch pruning} mechanism that combines soft and hard merging to control mapping growth while preserving beneficial routing decisions under a configurable compilation budget.
    \item We introduce a \textbf{Loop optimization} technique that constructs an optimized set of loop-entry mappings and minimizes the cost of restoring loop-exit mappings to this set, supporting loops with statically unknown iteration counts.
    \item We propose a \textbf{Branch prediction} mechanism that enables path-specific lookahead for routing preceding circuit segments and exploits measurement statistics across shots to reduce expected routing and misprediction correction overhead.
\end{itemize}

\section{Background}
\label{sec:background}

\begin{figure}[t]
    \centering
    \includegraphics[width=\columnwidth]{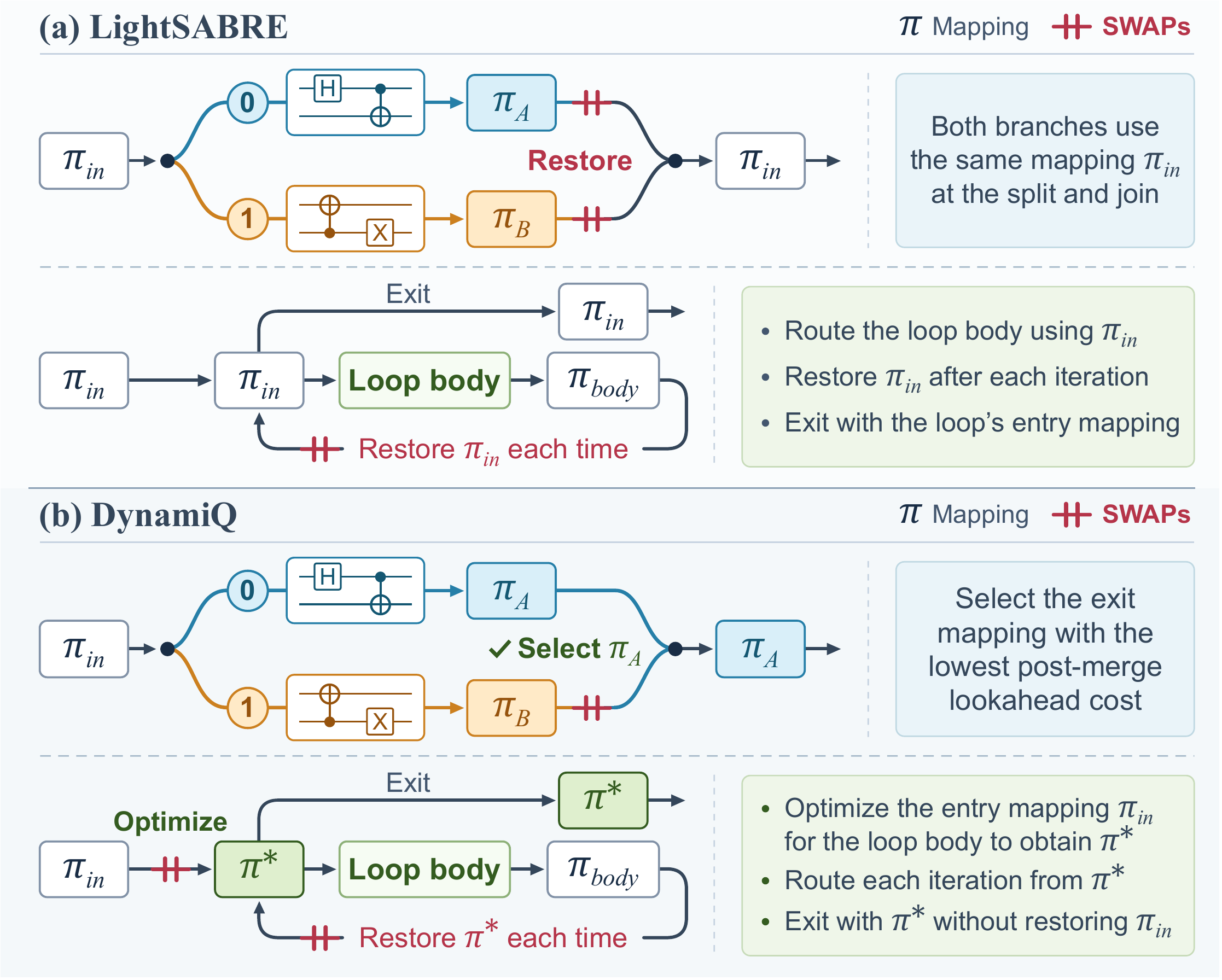}
    \caption{Mapping reconciliation for conditional branches and loops in (a) LightSABRE and (b) DynamiQ.}
    \label{fig:background}
\end{figure}

On hardware with limited connectivity, a router inserts SWAP gates to bring the operands of a two-qubit gate onto adjacent physical qubits~\cite{li2019tackling,cowtan2019qubit,zou2024lightsabre,richter2026depth}. Each SWAP changes the logical-to-physical mapping $\pi$~\cite{li2019tackling,cowtan2019qubit}. Since different branches in dynamic circuits may require different SWAP sequences, the physical operands of a gate after the join may depend on the branch taken~\cite{zou2024lightsabre,benbetka2027mapping}. Converting the branch exit mappings to a common mapping is known as \emph{mapping reconciliation}.

\begin{figure*}[t]
  \centering
  \includegraphics[width=\textwidth]{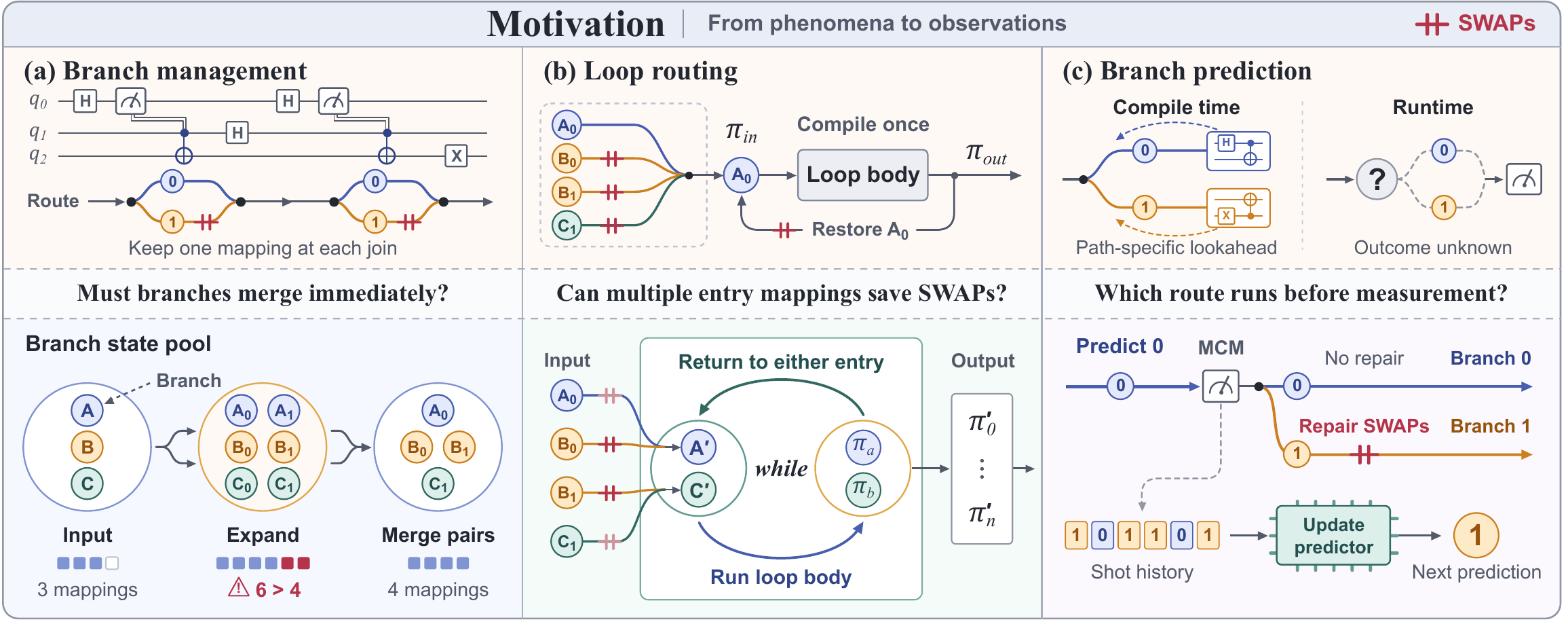}\vspace{0pt}
  \caption{Motivating observations for DynaMAP.
   }
   
  \label{fig:motivation}
\end{figure*}

\textbf{LightSABRE} \cite{zou2024lightsabre} scores candidate SWAPs based on the distances between qubit pairs that interact in the front layer and in a lookahead set of upcoming gates. When a conditional becomes executable, LightSABRE recursively routes each branch from the same entry mapping $\pi_{\mathrm{in}}$. In Figure \ref{fig:background}(a), the two branches produce exit mappings $\pi_A$ and $\pi_B$. LightSABRE appends SWAPs to each branch to restore $\pi_{\mathrm{in}}$. This lets the router account for gates after the join when evaluating SWAPs before the split, without including either branch in the lookahead set.

For loops, LightSABRE routes the body once from $\pi_{\mathrm{in}}$. At the end of each iteration, a sequence of SWAPs restores $\pi_{\mathrm{in}}$ from the body's exit mapping $\pi_{\mathrm{body}}$. Each iteration can thus reuse the same physical instructions even when the iteration count is unknown at compile time.

\textbf{DynamiQ} \cite{benbetka2027mapping} selects the common mapping from the branch exit mappings. It scores each candidate over a lookahead window of gates following the join, accounting for qubit distances, gate criticality, and hardware error rates. In Figure \ref{fig:background}(b), $\pi_A$ receives the lowest score. Only the branch ending in $\pi_B$ requires additional SWAPs to reach $\pi_A$.

For loops, DynamiQ alternates forward and backward routing passes over the loop body to find a steady-state mapping $\pi^*$. It converts $\pi_{\mathrm{in}}$ to $\pi^*$ once before the loop, allowing the cost of this conversion to be amortized over multiple iterations. At the end of each iteration, SWAPs restore $\pi^*$. Execution continues from $\pi^*$ after the loop, avoiding a final conversion back to $\pi_{\mathrm{in}}$.

\section{Motivation}
\label{sec:motivation}

In this section, we present three observations that motivate the design of our framework.

\subsection{Branch Management}

As discussed in Section \ref{sec:background}, existing routing methods maintain a single mapping at each control-flow join. As illustrated in Figure \ref{fig:motivation}(a), additional SWAPs are introduced to reconcile divergent branch mappings after each conditional structure. As the number of control structures increases, such reconciliation overhead accumulates throughout the circuit.

However, immediately reconciling divergent mappings may be unnecessary. Subsequent operations can be directly mapped and executed under each branch's respective exit mapping. Therefore, different branches can retain their own mappings and proceed independently to subsequent circuit segments without incurring immediate reconciliation overhead.

\textbf{Observation 1.} Although continuously preserving all branches may lead to exponential growth in compilation complexity, available compilation resources can accommodate multiple branches. For example, as shown in the lower part of Figure \ref{fig:motivation}(a), three input mappings expand into six mappings after a conditional structure. Given a resource budget of four mappings, merging two pairs of branches is sufficient to satisfy the resource constraint, allowing the remaining four mappings to participate in subsequent routing. So the timing and extent of branch merging can be flexibly determined according to mapping similarity and available compilation resources, providing opportunities to reduce reconciliation overhead.

\begin{figure*}[t]
  \centering
  \includegraphics[width=\textwidth]{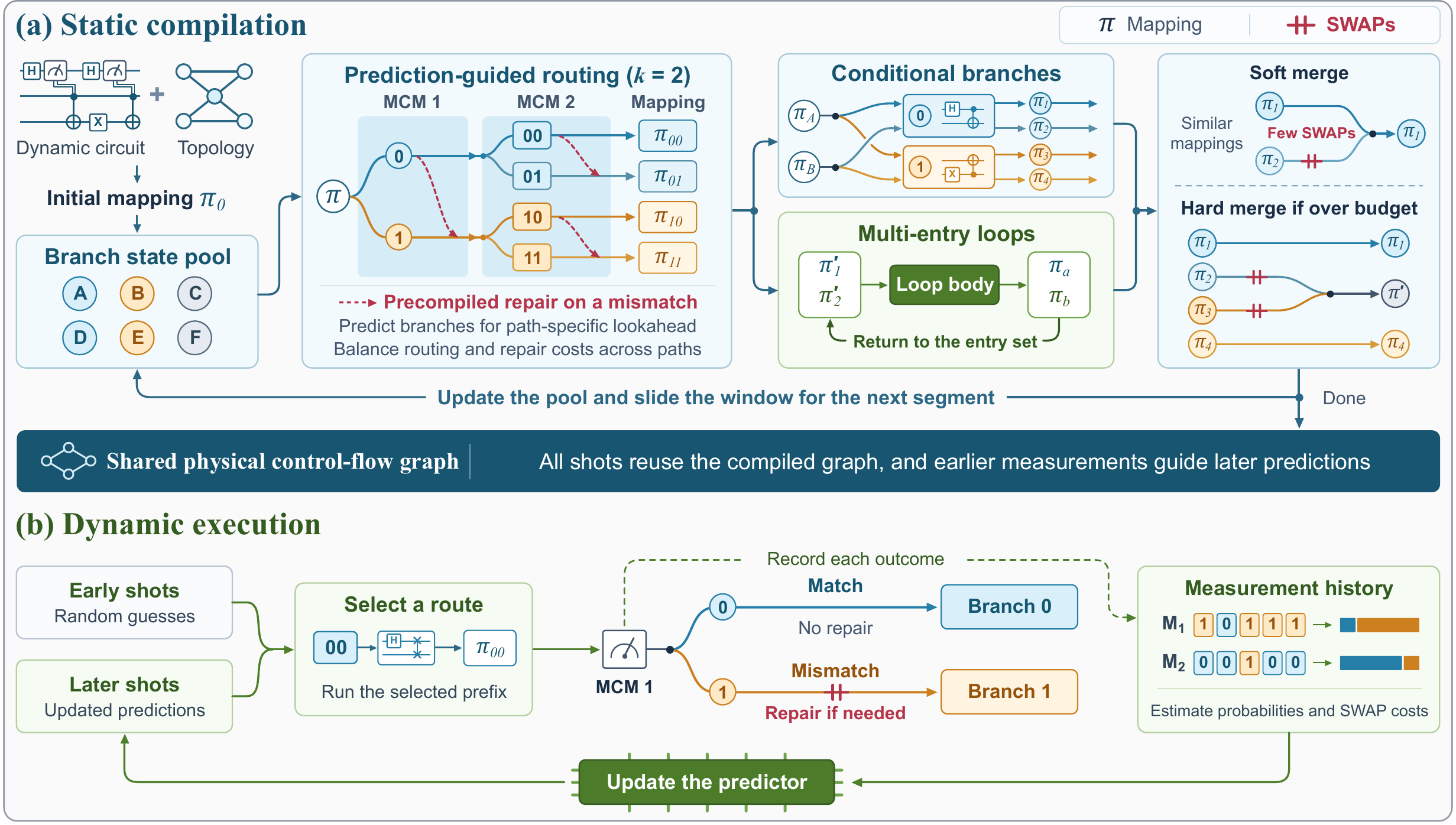}\vspace{0pt}
  \caption{Overview of the DynaMAP framework: (a) static compilation flow; (b) dynamic execution mechanism.
   }
   
  \label{fig:framework}
\end{figure*}

\subsection{Loop Routing}

Unlike conditional structures, loops may execute an unknown number of iterations at runtime. To enable repeated execution of a statically compiled loop body, existing methods restore the mapping at the end of each iteration to a predetermined entry mapping. Consequently, even a small mapping restoration cost can accumulate into substantial execution overhead over numerous iterations.

With multiple mappings preserved, additional optimization opportunities emerge. As illustrated in Figure \ref{fig:motivation}(b), four mappings reach the loop entrance. Selecting a single entry mapping $A_0$ requires transforming the other mappings into $A_0$ and subsequently restoring the loop exit mapping to $A_0$ before each following iteration.

\textbf{Observation 2.} Alternatively, repeated execution of a statically compiled loop body can be supported by a set of entry mappings. Specifically, we can construct an optimized entry mapping set $\{A', C'\}$ according to the qubit interactions within the loop body and compile a corresponding loop body for each entry mapping. After an iteration, either exit mapping $\pi_a$ or $\pi_b$ can be transformed into whichever entry mapping in the set requires fewer SWAPs. Optimizing this entry mapping set thus provides greater flexibility in minimizing mapping restoration overhead across iterations.

\subsection{Branch Prediction}

The benefits of preserving multiple branches can be further extended to routing decisions preceding control structures. During routing, lookahead information guides SWAP selection by accounting for upcoming qubit interactions. However, different branches of a conditional structure may exhibit substantially different interaction patterns, leading to conflicting preferences for the entry mapping of the structure.

As illustrated in Figure \ref{fig:motivation}(c), independently considering the future interactions of each branch allows the compiler to generate multiple routing solutions for the preceding circuit. Each solution is optimized for a particular branch. However, selecting the appropriate solution at runtime presents a challenge, since the measurement outcome determining the actual branch remains unknown when the preceding circuit is executed.

\textbf{Observation 3.} We observe that quantum circuits are typically executed repeatedly over numerous shots. Historical measurement outcomes can therefore provide useful information for predicting subsequent branch outcomes. In Figure \ref{fig:motivation}(c), a prediction of 0 selects the routing solution optimized for branch 0. If the prediction is correct, execution proceeds directly; otherwise, additional SWAPs transform the current mapping into a compatible entry mapping for branch 1. As measurement statistics accumulate across shots, the estimated branch probabilities can guide subsequent routing selections by jointly considering routing benefits and misprediction costs. Overall, this repetitive execution of quantum circuits provides opportunities to exploit historical measurement statistics for branch-specific lookahead optimization, potentially reducing overall routing overhead despite the additional cost of misprediction recovery.

\section{Design of DynaMAP}
\label{sec:design}

Figure \ref{fig:framework} presents the overall framework of \textbf{DynaMAP}, which consists of two stages: \emph{static compilation} and \emph{dynamic execution}. During static compilation, DynaMAP compiles a dynamic quantum circuit into a shared physical control-flow graph that preserves multiple routing paths across control-flow branches along with precompiled repair sequences for handling mispredictions. During dynamic execution, all shots reuse this compiled graph without runtime recompilation, leveraging measurement outcomes accumulated from earlier shots to select lower-overhead routing paths for subsequent shots.

\subsection{Static Compilation}
\label{sec:static-compilation}
 
\textbf{Branch state pool.}
Given a dynamic quantum circuit and a hardware coupling graph, DynaMAP first generates an initial logical-to-physical qubit mapping $\pi_0$ and initializes a branch state pool $\mathcal{S}$ with a single state. Each state in $\mathcal{S}$ records its current qubit mapping, logical circuit position, gates completed within the current segment, front layer, enclosing control structures, and remaining branch predictions. As compilation encounters control-flow branches, the pool expands to track multiple active mappings concurrently rather than forcing divergent branches to reconcile into a single mapping at every control-flow join, allowing each branch to retain its own mapping. Moreover, if two branches reach the same logical position with identical mappings and remaining routing states, they share the same subsequent compiled circuit to avoid redundant compilation.

\textbf{Prediction-guided routing.}
We refer to a sequence of gates with no intervening control decisions as a \emph{static segment}. Before routing a static segment under an incoming mapping $\pi$, DynaMAP expands a lookahead window covering up to $k$ upcoming control decisions. In Figure~\ref{fig:framework}(a), setting $k=2$ over two consecutive binary mid-circuit measurements (MCMs) produces four prediction sequences: $00$, $01$, $10$, and $11$. Each prediction specifies which future qubit interactions are exposed to the lookahead window when routing the segment preceding the first MCM. Even though $00$ and $01$ follow the same arm at the first conditional, they expose different interactions after the second MCM, which can alter SWAP choices prior to the first measurement.

For each prediction, a router schedules executable gates from the front layer and scores candidate SWAPs using both the front layer and the prediction-specific lookahead. Routing the same logical segment under different predictions can yield distinct mappings ($\pi_{00}$, $\pi_{01}$, $\pi_{10}$, and $\pi_{11}$); however, optimizing each predicted path in isolation can cause these mappings to diverge substantially, making mispredictions expensive to repair. To mitigate this, DynaMAP jointly optimizes the routing of the preceding circuit by balancing the routing gain from prediction-specific lookahead against the mapping conversion overhead incurred upon a misprediction.

\textbf{Conditional branches.}
At a conditional structure, DynaMAP independently compiles both branches for each incoming mapping, recursively handling any nested conditionals or loops. As shown in Figure \ref{fig:framework}(a), incoming mappings $\pi_A$ and $\pi_B$ produce $\pi_1$ and $\pi_2$ along branch~0, and $\pi_3$ and $\pi_4$ along branch~1; all four exit mappings are retained at the join for routing the subsequent segment. To handle mispredictions, DynaMAP also precompiles repair paths that convert the current mapping into an entry mapping of the actual branch when a measurement outcome differs from the prediction. For example, suppose DynaMAP predicts $00$, but the first MCM yields $1$. If the second MCM remains reachable along branch~1, DynaMAP retains the predicted outcome $0$, selects the entry mapping corresponding to $10$ with the lowest estimated conversion cost, and inserts the required repair SWAPs. Any predictions for nested decisions that become unreachable are discarded.

\textbf{Multi-entry loops.}
When looking ahead across a loop, DynaMAP follows the loop body if the prediction is to enter the loop and the post-loop circuit if the prediction is to skip it. For paths entering the loop, DynaMAP constructs a set of entry mappings $\Pi'$ based on the incoming mappings and the qubit interactions within the loop body, allowing $\vert{}\Pi'\vert{}$ to differ from the number of incoming mappings while balancing the SWAP costs of entering $\Pi'$, routing the body, and returning to $\Pi'$. Once $\Pi'$ is determined, DynaMAP compiles a reusable loop body for each entry mapping in $\Pi'$, recursively handling any nested control structures. As shown in Figure~\ref{fig:framework}(a), an iteration starting from $\pi'_1$ may exit with mapping $\pi_a$; if converting $\pi_a$ to $\pi'_2$ requires fewer SWAPs than returning to $\pi'_1$, the back edge connects to the loop body compiled for $\pi'_2$. Because every back edge targets a precompiled entry in $\Pi'$, the compiled bodies can support any number of iterations. When the loop terminates, its exit mappings join those of the paths that skipped the loop.

\textbf{Soft merging.} To keep the branch state pool from growing too large, DynaMAP merges states that share the same remaining circuit and compatible predictions. During routing, soft merging combines two such states whenever one mapping can be converted into the other with only a small number of SWAPs. If a short SWAP sequence exists between the two mappings along hardware edges, DynaMAP retains the mapping that better matches upcoming qubit interactions and inserts the conversion SWAPs along the other path.

\textbf{Hard merging.} At conditional and loop exits, DynaMAP limits the number of distinct mappings among mergeable states to at most $\ell$. If this limit is exceeded, DynaMAP clusters the mappings by conversion distance and selects an existing mapping from each cluster as its representative based on conversion cost and upcoming qubit interactions. For example, with $\ell=3$, merging $\pi_2$ and $\pi_3$ selects one of them as $\pi'$, leaving $\{\pi_1, \pi', \pi_4\}$; the other path is converted to $\pi'$ so that both share the subsequent compiled circuit.

After passing each branch decision, DynaMAP drops the prediction for that branch, keeps the remaining predictions, and shifts the lookahead window forward to cover upcoming branches. The updated states in the pool then serve as the inputs for compiling the next segment. Once static compilation finishes, the resulting physical control-flow graph contains all routed segments, branch transitions, repair SWAPs, and loop back edges, allowing execution to switch directly between paths without computing new mappings or SWAPs at runtime.

\subsection{Dynamic Execution}
\label{sec:dynamic-execution}

\textbf{Branch probability estimation.} DynaMAP uses a small fraction of early shots to estimate branch probabilities. During these shots, it randomly selects among the available predictions and records the measurement outcome at each branch. For a measurement $M$, the estimated probability $\widehat{P}_M(r)$ is the fraction of visits to $M$ that yield outcome $r$. In Figure~\ref{fig:framework}(b), four of the five visits to $M_1$ yield $1$, whereas four of the five visits to $M_2$ yield $0$.

\textbf{Route selection.} For the remaining shots, DynaMAP combines these probability estimates with the SWAP counts in the precompiled graph. At each decision point, let $C(p,r)$ be the expected number of SWAPs to finish the circuit under prediction $p$ when the next measurement yields $r$, including the prefix SWAPs, any repair SWAPs, and the expected SWAPs for the remaining circuit. DynaMAP computes $C(p,r)$ by propagating expected costs backward through acyclic regions and solving the cost equations across loops. For a binary measurement $M$, it selects $p^{*}=\arg\min_{p} \sum_{r\in\{0,1\}} \widehat{P}_M(r)\,C(p,r)$. For example, although the history of $M_1$ weights $C(p,0)$ and $C(p,1)$ by $0.2$ and $0.8$, a route for $0$ can still have a lower expected cost if repairing a mispredicted $1$ is expensive.

\textbf{Route execution.} Figure~\ref{fig:framework}(b) shows a shot where DynaMAP selects prediction $00$, executes the corresponding physical prefix, and measures the physical qubit assigned by $\pi_{00}$. If the outcome is $0$, execution enters branch~0 directly; if it is $1$, any required precompiled repair SWAPs are applied before entering branch~1. The prediction affects only how the prefix is routed, whereas the actual measurement outcome always determines which logical branch executes. Each outcome updates the measurement history for subsequent shots, while all shots reuse the same precompiled control-flow graph.

\section{Evaluation}
\label{sec:eval}

\subsection{Experimental Setup}

\textbf{Platform.} We conduct all experiments on a Windows~11 machine with an Intel Core Ultra~9 285H CPU and 32~GB RAM, using Python~3.14.11~\cite{psf2026python31411} and Qiskit~2.6.3~\cite{qiskit2024,treinish2026qiskit263}.

\textbf{Baselines.} We compare DynaMAP against Qiskit's LightSABRE~\cite{zou2024lightsabre} and DynamiQ~\cite{benbetka2027mapping}. Each baseline uses its own initial mapping method, whereas DynaMAP uses SabreLayout for initialization.

\textbf{Benchmarks.} We evaluate 10 dynamic benchmark classes across two categories. The first category consists of seven algorithmic circuits: Rodeo~\cite{choi2021rodeo,yeo2026rodeo} performs eigenstate preparation with early termination; Instantaneous Quantum Polynomial (IQP)~\cite{shepherd2009temporally,cao2026measurement} implements quantum sampling with conditional phase corrections; Measurement-based Uncomputation~\cite{gidney2018halving} uncomputes ancillas in quantum arithmetic; Quantum Walk~\cite{krovi2006hitting} runs repeat-until-hit search on a hypercube; Hamming~\cite{chao2018quantum,steane1997active} performs stabilizer checks with repeat-until-success ancilla verification; Hypergraph Product (HGP)~\cite{tillich2014quantum,berthusen2025adaptive} executes adaptive syndrome extraction; and Steane~\cite{steane1997active,weinstein2015syndrome} runs multi-round syndrome extraction with verified ancillas. The second category consists of synthetic circuits generated by DynamiQ's benchmark generator (d-QUEKO~\cite{benbetka2027mapping}) under three control-flow structures: pure conditionals (d-QUEKO-If), pure loops (d-QUEKO-While), and mixed conditionals and loops (d-QUEKO-Mixed).

\textbf{Hardware modeling.} All circuits are mapped onto 2D nearest-neighbor rectangular grids sized to each circuit's qubit count, with bidirectional edges and unit SWAP cost. This topology reflects both superconducting processors~\cite{arute2019quantum,wu2021strong} and logical qubit layouts in surface codes with lattice surgery~\cite{horsman2012surface,litinski2019game,beverland2022surface,gidney2025yoked}.

\textbf{Evaluation setup.} Each control node has a fixed branch probability drawn from $U(0,1)$; measurement outcomes are sampled independently on every visit and shared across all compilers. Each circuit is compiled once and executed for 1,100 shots. DynaMAP predicts $k = 3$ upcoming measurements and limits the number of distinct mappings per mergeable group to $\ell \in \{32, 64, 128\}$, spending the first 100 shots to estimate branch probabilities and routing the remaining 1,000 shots by minimum expected SWAP cost. We evaluate routing overhead by the average SWAP count $\overline{S}$ over all 1,100 shots and the relative SWAP reduction over each baseline.

\begin{figure}[t]
    \centering
    \includegraphics[width=\columnwidth]{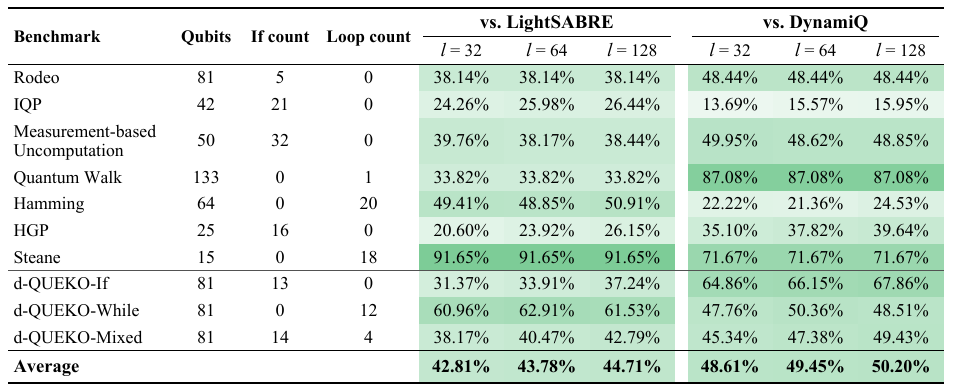}
    \caption{Relative expected SWAP reduction of DynaMAP over two baselines under mapping budgets $\ell \in \{32, 64, 128\}$.}
    \label{fig:results}
\end{figure}

\subsection{Experimental Results}

Figure~\ref{fig:results} reports the relative reduction in expected SWAP count achieved by DynaMAP over LightSABRE and DynamiQ across all 10 benchmarks under mapping budgets $\ell \in \{32, 64, 128\}$. Across all benchmarks, DynaMAP reduces expected SWAP overhead in every single case, consistently outperforming both baselines across a wide spectrum of circuit scales and control-flow structures. On average, DynaMAP lowers expected SWAP counts by 42.81\%--44.71\% relative to LightSABRE and by 48.61\%--50.20\% relative to DynamiQ. 

Compared with LightSABRE, DynaMAP achieves an average SWAP reduction of up to 44.71\%, with the magnitude of improvement closely tracking the control-flow structure of each benchmark. The most pronounced savings arise on multi-loop circuits: DynaMAP reaches a suite-high reduction of 91.65\% on Steane, followed by substantial reductions of 62.91\% on d-QUEKO-While and 50.91\% on Hamming. Strong gains likewise extend to conditional and mixed-control benchmarks, where DynaMAP reduces expected SWAP overhead by 42.79\% on d-QUEKO-Mixed and 39.76\% on Measurement-based Uncomputation. Importantly, the suite-wide average is not driven solely by high-gain outliers; even on the two lowest-gain benchmarks, HGP and IQP, DynaMAP still eliminates more than 20\% of expected SWAPs. Moreover, these benefits carry over effectively to large-scale circuits: on Quantum Walk (133 qubits), the largest benchmark in our evaluation, DynaMAP cuts expected SWAP overhead by 33.82\%.

Compared with DynamiQ, DynaMAP achieves an average SWAP reduction of up to 50.20\%, with per-benchmark reductions peaking at 87.08\%. Across all benchmarks, the differences in comparison results against the two baselines stem primarily from how each framework adapts to different circuit structures.

\section{Related work}

\textbf{Qubit routing.} Quantum circuits generally assume all-to-all connectivity among logical qubits, whereas physical qubits on most quantum processors have limited connectivity, necessitating qubit routing to bridge this gap~\cite{childs2019circuit,cowtan2019qubit,pozzi2022using}. Prior research has explored mathematical optimization, exact search, and heuristic algorithms to reduce qubit routing overhead~\cite{nannicini2023optimal,valois2026poqita}. SABRE~\cite{li2019tackling} employs lookahead heuristics to guide SWAP selection, while ForeSight~\cite{das2022foresight} maintains multiple candidates to avoid premature routing decisions. These approaches primarily target static circuits with predetermined qubit interactions.

\textbf{Dynamic circuit compilation.} The introduction of mid-circuit measurements and classical control flow complicates qubit routing, as different execution paths may produce divergent qubit mappings~\cite{zou2024lightsabre,benbetka2027mapping}. Cubeddu et al.~\cite{cubeddu2019introducing} introduce control-flow-aware qubit allocation through dominance analysis. Sword~\cite{chen2026framework}, LightSABRE~\cite{zou2024lightsabre}, and DynamiQ~\cite{benbetka2027mapping} further address mapping inconsistencies across control-flow boundaries through different reconciliation strategies. While Sword and LightSABRE restore the original entry mapping, DynamiQ optimizes the common exit mapping and loop-entry mapping to reduce reconciliation overhead. Schulte and Wille~\cite{schulte2026shuttling} address similar mapping inconsistencies in QCCD ion shuttling.

To avoid frequent mapping alignment without excessive compilation cost, DynaMAP retains multiple qubit mappings across branch joins and loops instead of forcing a single mapping. Before control-flow blocks, it uses past measurement statistics to predict branch outcomes and looks ahead along each path, choosing routes that minimize expected SWAP counts including misprediction recovery.

\section{Discussion and Conclusion}

This paper presents DynaMAP, a qubit routing framework for dynamic quantum circuits. Rather than enforcing a single mapping across branch joins and loops, DynaMAP retains a bounded set of mappings and applies prediction-driven lookahead before control structures to minimize expected SWAP cost. Experimental results demonstrate its effectiveness across diverse dynamic quantum circuits.

While DynaMAP substantially reduces SWAP overhead, several directions remain for future work, including incorporating hardware noise and measurement latency into the cost model, evaluating instruction-memory and feed-forward overheads, and co-designing the lookahead window and merging policy.

\bibliographystyle{unsrt}
\bibliography{references}

@article{corcoles2021exploiting,
  author    = {Antonio D. C{\'o}rcoles and Maika Takita and Ken Inoue and Scott Lekuch and Zlatko K.
              Minev and Jerry M. Chow and Jay M. Gambetta},
  title     = {Exploiting Dynamic Quantum Circuits in a Quantum Algorithm with Superconducting
              Qubits},
  journal   = {Phys. Rev. Lett.},
  volume    = {127},
  number    = {10},
  articleno = {100501},
  year      = {2021},
  note      = {{Art. no.}~100501},
  doi       = {10.1103/PhysRevLett.127.100501}
}

@article{baumer2024efficient,
  author    = {Elisa B{\"a}umer and Vinay Tripathi and Derek S. Wang and Patrick Rall and Edward H.
              Chen and Swarnadeep Majumder and Alireza Seif and Zlatko K. Minev},
  title     = {Efficient Long-Range Entanglement Using Dynamic Circuits},
  journal   = {PRX Quantum},
  volume    = {5},
  number    = {3},
  articleno = {030339},
  year      = {2024},
  note      = {{Art. no.}~030339},
  doi       = {10.1103/PRXQuantum.5.030339}
}

@article{chen2026framework,
  author  = {Fangzheng Chen and Hao Fu and Mingzheng Zhu and Chi Zhang and Wei Xie and Xiang-Yang
            Li},
  title   = {A Framework for Dynamic Quantum Circuit Execution: Balancing Effectiveness and
            Efficiency},
  journal = {IEEE Trans. Comput.-Aided Design Integr. Circuits Syst.},
  volume  = {45},
  number  = {6},
  pages   = {2583--2596},
  year    = {2026},
  doi     = {10.1109/TCAD.2025.3626447}
}

@article{lee2026rapid,
  author    = {Tsai-Chen Lee and Jacquelyn Ho and Yue-Hui Lu and Tai Xiang and Nathaniel B. Vilas
              and Zhenjie Yan and Dan M. Stamper-Kurn},
  title     = {Rapid Cavity-Based Midcircuit Measurement and Feedforward in a Neutral Atom Array},
  journal   = {Phys. Rev. Lett.},
  volume    = {137},
  number    = {20},
  articleno = {203601},
  year      = {2026},
  note      = {{Art. no.}~203601},
  doi       = {10.1103/q8k6-mj9z}
}

@inproceedings{shirgure2026scalable,
  author    = {Sumeet Shirgure and Efekan K{\"o}kc{\"u} and Anupam Mitra and Wibe Albert de Jong and
              Costin Iancu and Siyuan Niu},
  title     = {Scalable Benchmarking Framework for Dynamic Quantum Circuits},
  booktitle = {Proc. 59th {IEEE/ACM} Int. Symp. Microarchitecture ({MICRO})},
  year      = {2026},
  url       = {https://arxiv.org/abs/2604.03360}
}

@misc{wang2026realization,
  author        = {Wei-Ting Wang and Ching-Ray Chang},
  title         = {Realization of Discrete-Time Quantum Walks via Dynamic Circuits},
  howpublished  = {{arXiv}:2612.05627},
  year          = {2026},
  archivePrefix = {arXiv},
  eprint        = {2612.05627},
  primaryClass  = {quant-ph},
  url           = {https://arxiv.org/abs/2612.05627}
}

@article{ryananderson2021realization,
  author    = {C. Ryan-Anderson and J. G. Bohnet and K. Lee and D. Gresh and A. Hankin and J. P.
              Gaebler and D. Francois and A. Chernoguzov and D. Lucchetti and N. C. Brown and T. M.
              Gatterman and S. K. Halit and K. Gilmore and J. A. Gerber and B. Neyenhuis and D.
              Hayes and R. P. Stutz},
  title     = {Realization of Real-Time Fault-Tolerant Quantum Error Correction},
  journal   = {Phys. Rev. X},
  volume    = {11},
  number    = {4},
  articleno = {041058},
  year      = {2021},
  note      = {{Art. no.}~041058},
  doi       = {10.1103/PhysRevX.11.041058}
}

@article{perlin2026fault,
  author    = {Michael A. Perlin and Zichang He and Anthony {Alexiades Armenakas} and Pablo
              Andres-Martinez and Tianyi Hao and Dylan A. Herman and Yuwei Jin and Karl Mayer and
              Chris N. Self and David Amaro and Ciaran Ryan-Anderson and Ruslan Shaydulin},
  title     = {Fault-Tolerant Execution of Error-Corrected Quantum Algorithms},
  journal   = {Phys. Rev. X},
  volume    = {16},
  number    = {4},
  articleno = {041048},
  year      = {2026},
  note      = {{Art. no.}~041048},
  doi       = {10.1103/gnq3-c2df}
}

@misc{venere2026realtime,
  author        = {Marco Venere and M. Subhi {Abo Rdan} and Adrian Liu and Andi Gu and Juan Pablo
                  {Bonilla Ataides} and Ipek Eryilmaz and Marco D. Santambrogio and Soonwon Choi and
                  Mikhail Lukin and Susanne F. Yelin and Jason Cong and Hengyun Zhou},
  title         = {Real-Time Dynamic Decoding for Fast Transversal Architectures},
  howpublished  = {{arXiv}:2612.40740},
  year          = {2026},
  archivePrefix = {arXiv},
  eprint        = {2612.40740},
  primaryClass  = {quant-ph},
  url           = {https://arxiv.org/abs/2612.40740}
}

@misc{zou2024lightsabre,
  author        = {Henry Zou and Matthew Treinish and Kevin Hartman and Alexander Ivrii and Jake
                  Lishman},
  title         = {{LightSABRE}: A Lightweight and Enhanced {SABRE} Algorithm},
  howpublished  = {{arXiv}:2409.08368},
  year          = {2024},
  archivePrefix = {arXiv},
  eprint        = {2409.08368},
  primaryClass  = {quant-ph},
  doi           = {10.48550/arXiv.2409.08368},
  url           = {https://arxiv.org/abs/2409.08368}
}

@inproceedings{benbetka2027mapping,
  author    = {Marouane Benbetka and Merwan Bekkar and Bokyeong Yoon and Riyadh Baghdadi and Martin
              Kong},
  title     = {Mapping Dynamic, Hierarchical Quantum Circuits},
  booktitle = {Proc. Int. Symp. Code Generation and Optimization ({CGO})},
  year      = {2027},
  note      = {in press},
  url       = {https://arxiv.org/abs/2609.08075}
}

@misc{schulte2026shuttling,
  author        = {Linus Schulte and Robert Wille},
  title         = {Shuttling Compilation for Dynamic Quantum Programs on {QCCD} Architectures},
  howpublished  = {{arXiv}:2612.25317},
  year          = {2026},
  archivePrefix = {arXiv},
  eprint        = {2612.25317},
  primaryClass  = {quant-ph},
  url           = {https://arxiv.org/abs/2612.25317}
}

@inproceedings{li2019tackling,
  author    = {Li, Gushu and Ding, Yufei and Xie, Yuan},
  title     = {Tackling the Qubit Mapping Problem for {NISQ}-Era Quantum Devices},
  booktitle = {Proc. 24th Int. Conf. Architectural Support for Programming Languages and Operating
              Systems ({ASPLOS})},
  pages     = {1001--1014},
  publisher = {{ACM}},
  year      = {2019},
  doi       = {10.1145/3297858.3304023}
}

@inproceedings{cowtan2019qubit,
  author    = {Cowtan, Alexander and Dilkes, Silas and Duncan, Ross and Krajenbrink, Alexandre and
              Simmons, Will and Sivarajah, Seyon},
  title     = {On the Qubit Routing Problem},
  booktitle = {Proc. 14th Conf. Theory of Quantum Computation, Communication and Cryptography
              ({TQC})},
  series    = {{LIPIcs}},
  volume    = {135},
  pages     = {5:1--5:32},
  publisher = {Schloss Dagstuhl},
  year      = {2019},
  doi       = {10.4230/LIPIcs.TQC.2019.5}
}

@misc{richter2026depth,
  author        = {Richter, Marvin and Granath, Mats and Frisk Kockum, Anton},
  title         = {Depth-optimal qubit routing with constraint programming},
  howpublished  = {{arXiv}:2612.24816},
  year          = {2026},
  archivePrefix = {arXiv},
  eprint        = {2612.24816},
  primaryClass  = {quant-ph},
  url           = {https://arxiv.org/abs/2612.24816}
}

@misc{qiskit2024,
  author        = {Javadi-Abhari, Ali and Treinish, Matthew and Krsulich, Kevin and Wood,
                  Christopher J. and Lishman, Jake and Gacon, Julien and Martiel, Simon and Nation,
                  Paul D. and Bishop, Lev S. and Cross, Andrew W. and Johnson, Blake R. and
                  Gambetta, Jay M.},
  title         = {Quantum computing with {Qiskit}},
  howpublished  = {{arXiv}:2405.08810},
  year          = {2024},
  archivePrefix = {arXiv},
  eprint        = {2405.08810},
  primaryClass  = {quant-ph},
  doi           = {10.48550/arXiv.2405.08810},
  url           = {https://arxiv.org/abs/2405.08810}
}

@misc{treinish2026qiskit263,
  author       = {Treinish, Matthew and Lishman, Jake and Bello, Luciano and Gambetta, Jay and
                 Rodr{\'i}guez, Diego M. and Gacon, Julien and Marques, Manoel and Nation, Paul and
                 Wood, Christopher J. and Ivrii, Alexander and {ewinston} and Gomez, Juan and Chen,
                 Richard and Cross, Andrew and Krsulich, Kevin and Wood, Steve and Kanazawa, Naoki
                 and Pe{\~n}a Tapia, Elena and Capelluto, Lauren and Alexander, Thomas and Sanchez,
                 Raynel and Arellano, Eric and Hamamura, Ikko and Garion, Shelly and Navarro, Edwin
                 and Imamichi, Takashi and Hincks, Ian and Thomas, Soolu and Hartman, Kevin},
  title        = {{Qiskit/qiskit}: {Qiskit} 2.6.3},
  howpublished = {Zenodo},
  year         = {2026},
  month        = dec,
  version      = {2.6.3},
  doi          = {10.5281/zenodo.24786396},
  url          = {https://doi.org/10.5281/zenodo.24786396}
}

@misc{psf2026python31411,
  author       = {{Python Software Foundation}},
  title        = {{Python} 3.14.11},
  howpublished = {Computer software},
  year         = {2026},
  month        = dec,
  version      = {3.14.11},
  url          = {https://www.python.org/downloads/release/python-31411/}
}

@article{choi2021rodeo,
  author    = {Choi, Kenneth and Lee, Dean and Bonitati, Joey and Qian, Zhengrong and Watkins,
              Jacob},
  title     = {Rodeo Algorithm for Quantum Computing},
  journal   = {Phys. Rev. Lett.},
  volume    = {127},
  number    = {4},
  articleno = {040505},
  year      = {2021},
  note      = {{Art. no.}~040505},
  doi       = {10.1103/PhysRevLett.127.040505}
}

@misc{yeo2026rodeo,
  author        = {Yeo, Hyeonjun and Jeong, Jongin and Shin, Soyoung and Kim, Ha Eum},
  title         = {Rodeo Filtering for Direct Steady-State Estimation in Open Quantum Systems},
  howpublished  = {{arXiv}:2606.29218},
  year          = {2026},
  archivePrefix = {arXiv},
  eprint        = {2606.29218},
  primaryClass  = {quant-ph},
  doi           = {10.48550/arXiv.2606.29218},
  url           = {https://arxiv.org/abs/2606.29218}
}

@article{shepherd2009temporally,
  author  = {Shepherd, Dan and Bremner, Michael J.},
  title   = {Temporally unstructured quantum computation},
  journal = {Proc. R. Soc. A},
  volume  = {465},
  number  = {2105},
  pages   = {1413--1439},
  year    = {2009},
  doi     = {10.1098/rspa.2008.0443}
}

@article{cao2026measurement,
  author    = {Cao, Chenfeng and Eisert, Jens},
  title     = {Measurement-Driven Quantum Advantages in Shallow Circuits},
  journal   = {Phys. Rev. Lett.},
  volume    = {136},
  number    = {8},
  articleno = {080601},
  year      = {2026},
  note      = {{Art. no.}~080601},
  doi       = {10.1103/4b99-xmqn}
}

@article{gidney2018halving,
  author    = {Gidney, Craig},
  title     = {Halving the cost of quantum addition},
  journal   = {Quantum},
  volume    = {2},
  articleno = {74},
  year      = {2018},
  note      = {{Art. no.}~74},
  doi       = {10.22331/q-2018-06-18-74}
}

@article{krovi2006hitting,
  author    = {Krovi, Hari and Brun, Todd A.},
  title     = {Hitting time for quantum walks on the hypercube},
  journal   = {Phys. Rev. A},
  volume    = {73},
  number    = {3},
  articleno = {032341},
  year      = {2006},
  note      = {{Art. no.}~032341},
  doi       = {10.1103/PhysRevA.73.032341}
}

@article{chao2018quantum,
  author    = {Chao, Rui and Reichardt, Ben W.},
  title     = {Quantum Error Correction with Only Two Extra Qubits},
  journal   = {Phys. Rev. Lett.},
  volume    = {121},
  number    = {5},
  articleno = {050502},
  year      = {2018},
  note      = {{Art. no.}~050502},
  doi       = {10.1103/PhysRevLett.121.050502}
}

@article{steane1997active,
  author  = {Steane, A. M.},
  title   = {Active Stabilization, Quantum Computation, and Quantum State Synthesis},
  journal = {Phys. Rev. Lett.},
  volume  = {78},
  number  = {11},
  pages   = {2252--2255},
  year    = {1997},
  doi     = {10.1103/PhysRevLett.78.2252}
}

@article{tillich2014quantum,
  author  = {Tillich, Jean-Pierre and Z{\'e}mor, Gilles},
  title   = {Quantum {LDPC} Codes With Positive Rate and Minimum Distance Proportional to the Square
            Root of the Blocklength},
  journal = {IEEE Trans. Inf. Theory},
  volume  = {60},
  number  = {2},
  pages   = {1193--1202},
  year    = {2014},
  doi     = {10.1109/TIT.2013.2292061}
}

@article{berthusen2025adaptive,
  author    = {Berthusen, Noah and Tan, Shi Jie Samuel and Huang, Eric and Gottesman, Daniel},
  title     = {Adaptive Syndrome Extraction},
  journal   = {PRX Quantum},
  volume    = {6},
  number    = {3},
  articleno = {030307},
  year      = {2025},
  note      = {{Art. no.}~030307},
  doi       = {10.1103/ps3r-wf84}
}

@article{weinstein2015syndrome,
  author  = {Weinstein, Yaakov S.},
  title   = {Syndrome measurement strategies for the {[[7,1,3]]} code},
  journal = {Quantum Inf. Process.},
  volume  = {14},
  number  = {6},
  pages   = {1841--1854},
  year    = {2015},
  doi     = {10.1007/s11128-015-0988-y}
}

@article{arute2019quantum,
  author  = {Arute, Frank and Arya, Kunal and Babbush, Ryan and others},
  title   = {Quantum supremacy using a programmable superconducting processor},
  journal = {Nature},
  volume  = {574},
  number  = {7779},
  pages   = {505--510},
  year    = {2019},
  doi     = {10.1038/s41586-019-1666-5}
}

@article{wu2021strong,
  author    = {Wu, Yulin and Bao, Wan-Su and Cao, Sirui and others},
  title     = {Strong Quantum Computational Advantage Using a Superconducting Quantum Processor},
  journal   = {Phys. Rev. Lett.},
  volume    = {127},
  number    = {18},
  articleno = {180501},
  year      = {2021},
  note      = {{Art. no.}~180501},
  doi       = {10.1103/PhysRevLett.127.180501}
}

@article{horsman2012surface,
  author    = {Horsman, Dominic and Fowler, Austin G. and Devitt, Simon and Van Meter, Rodney},
  title     = {Surface code quantum computing by lattice surgery},
  journal   = {New J. Phys.},
  volume    = {14},
  number    = {12},
  articleno = {123011},
  year      = {2012},
  note      = {{Art. no.}~123011},
  doi       = {10.1088/1367-2630/14/12/123011}
}

@article{litinski2019game,
  author    = {Litinski, Daniel},
  title     = {A Game of Surface Codes: Large-Scale Quantum Computing with Lattice Surgery},
  journal   = {Quantum},
  volume    = {3},
  articleno = {128},
  year      = {2019},
  note      = {{Art. no.}~128},
  doi       = {10.22331/q-2019-03-05-128}
}

@article{beverland2022surface,
  author    = {Beverland, Michael and Kliuchnikov, Vadym and Schoute, Eddie},
  title     = {Surface Code Compilation via Edge-Disjoint Paths},
  journal   = {PRX Quantum},
  volume    = {3},
  number    = {2},
  articleno = {020342},
  year      = {2022},
  note      = {{Art. no.}~020342},
  doi       = {10.1103/PRXQuantum.3.020342}
}

@article{gidney2025yoked,
  author    = {Gidney, Craig and Newman, Michael and Brooks, Peter and Jones, Cody},
  title     = {Yoked surface codes},
  journal   = {Nat. Commun.},
  volume    = {16},
  articleno = {4498},
  year      = {2025},
  note      = {{Art. no.}~4498},
  doi       = {10.1038/s41467-025-59714-1}
}

@article{nannicini2023optimal,
  author    = {Nannicini, Giacomo and Bishop, Lev S. and G{\"u}nl{\"u}k, Oktay and Jurcevic, Petar},
  title     = {Optimal Qubit Assignment and Routing via Integer Programming},
  journal   = {ACM Trans. Quantum Comput.},
  volume    = {4},
  number    = {1},
  articleno = {7},
  numpages  = {31},
  year      = {2023},
  note      = {{Art. no.}~7},
  doi       = {10.1145/3544563}
}

@misc{valois2026poqita,
  author        = {Valois, Jean-Philippe and Melab, Nouredine},
  title         = {{POQitA}: A Scalable Parallel Branch-and-Bound for {SWAP}-Optimal Qubit Mapping},
  howpublished  = {{arXiv}:2612.15860},
  year          = {2026},
  archivePrefix = {arXiv},
  eprint        = {2612.15860},
  primaryClass  = {cs.DC},
  url           = {https://arxiv.org/abs/2612.15860}
}

@misc{das2022foresight,
  author        = {Das, Poulami and Vittal, Suhas K. and Qureshi, Moinuddin},
  title         = {{ForeSight}: Reducing {SWAP}s in {NISQ} Programs via Adaptive Multi-Candidate
                  Evaluations},
  howpublished  = {{arXiv}:2204.13142},
  year          = {2022},
  archivePrefix = {arXiv},
  eprint        = {2204.13142},
  primaryClass  = {quant-ph},
  doi           = {10.48550/arXiv.2204.13142},
  url           = {https://arxiv.org/abs/2204.13142}
}

@inproceedings{childs2019circuit,
  author    = {Childs, Andrew M. and Schoute, Eddie and Unsal, Cem M.},
  title     = {Circuit Transformations for Quantum Architectures},
  booktitle = {Proc. 14th Conf. Theory of Quantum Computation, Communication and Cryptography
              ({TQC})},
  series    = {{LIPIcs}},
  volume    = {135},
  pages     = {3:1--3:24},
  publisher = {Schloss Dagstuhl},
  year      = {2019},
  doi       = {10.4230/LIPIcs.TQC.2019.3}
}

@article{pozzi2022using,
  author    = {Pozzi, Matteo G. and Herbert, Steven J. and Sengupta, Akash and Mullins, Robert D.},
  title     = {Using Reinforcement Learning to Perform Qubit Routing in Quantum Compilers},
  journal   = {ACM Trans. Quantum Comput.},
  volume    = {3},
  number    = {2},
  articleno = {10},
  numpages  = {25},
  year      = {2022},
  note      = {{Art. no.}~10},
  doi       = {10.1145/3520434}
}

@misc{cubeddu2019introducing,
  author        = {Cubeddu, Michael and Finigan, Will and Lively, Thomas and Flick, Johannes and
                  Narang, Prineha},
  title         = {Introducing Control Flow in Qubit Allocation for Quantum {Turing} Machines},
  howpublished  = {{arXiv}:1907.07113},
  year          = {2019},
  archivePrefix = {arXiv},
  eprint        = {1907.07113},
  primaryClass  = {quant-ph},
  doi           = {10.48550/arXiv.1907.07113},
  url           = {https://arxiv.org/abs/1907.07113}
}

\end{document}